\documentclass[10pt,twocolumn,twoside]{IEEEtran}
\usepackage{cite}
\usepackage{amsmath,amssymb,amsfonts,amsthm}
\usepackage{algorithmic}
\usepackage{algorithm}
\usepackage{graphicx}
\usepackage{textcomp}
\usepackage{xcolor}

\usepackage{hyperref}
\usepackage{dsfont}

\newcommand{\dx}{\dot{x}}
\newcommand{\Ob}{\mathcal{O}}
\newcommand{\sgn}{\text{\normalfont sgn}}
\theoremstyle{plain}
\newtheorem{theorem}{Theorem}
\newtheorem{remark}{Remark}
\newtheorem{lemma}{Lemma}
\newtheorem{assumption}{Assumption}
\newtheorem{corollary}{Corollary}
\theoremstyle{definition}
\newtheorem{definition}{Definition}

\def\BibTeX{{\rm B\kern-.05em{\sc i\kern-.025em b}\kern-.08em
    T\kern-.1667em\lower.7ex\hbox{E}\kern-.125emX}}
\begin{document}
\title{Output-Equivalent Linear Dynamical Systems and Their Implications for Network Identification}


\author{Jaidev Gill and Jing Shuang (Lisa) Li
\thanks{
J. Gill acknowledges the support of the 
Natural Sciences and Engineering Research Council of Canada (NSERC), CGRSD-609128-2026.}
\thanks{J. Gill and J.S. Li are with the Department of Electrical Engineering and Computer Science, University of Michigan, Ann Arbor, MI, 48109, USA.
(e-mail: \{jaidevg, jslisali\}@umich.edu.)}
}

\maketitle

\begin{abstract}
Many engineering and scientific applications require us to identify a networked linear dynamical system from nodal time-series measurements.
However, standard methods neglect a key limitation: multiple networks can be consistent with given measurements.
Here, we study this limitation and derive conditions under which alternative networks yield \emph{exactly} and \emph{approximately} identical measurements. 
In the exact case, we show that such networks are related through the nullspace of the observability matrix of the true network; in the approximate case, they are related through an augmented observability Gramian.
For both cases, we also find the minimal-overlap network: this is the network that is consistent with the given measurements, whose edges minimally overlap with the true network.
This allows us to characterize false-positive and false-negative edge classifications.
In simulations, we find that when observing over 6\% of nodes in random network models, around 99\% of edges are correctly classified in the exact case. 
In the approximate case, even when the true network is sparse and observable, it can be misclassified as fully connected with nontrivial edge weights.
\end{abstract}


\section{Introduction}
\label{sec:introduction}

\begin{figure}[t!]
      \centering
      \includegraphics[clip, trim=2.1cm 2.5cm 5.9cm 2.55cm,width = 0.9\linewidth]{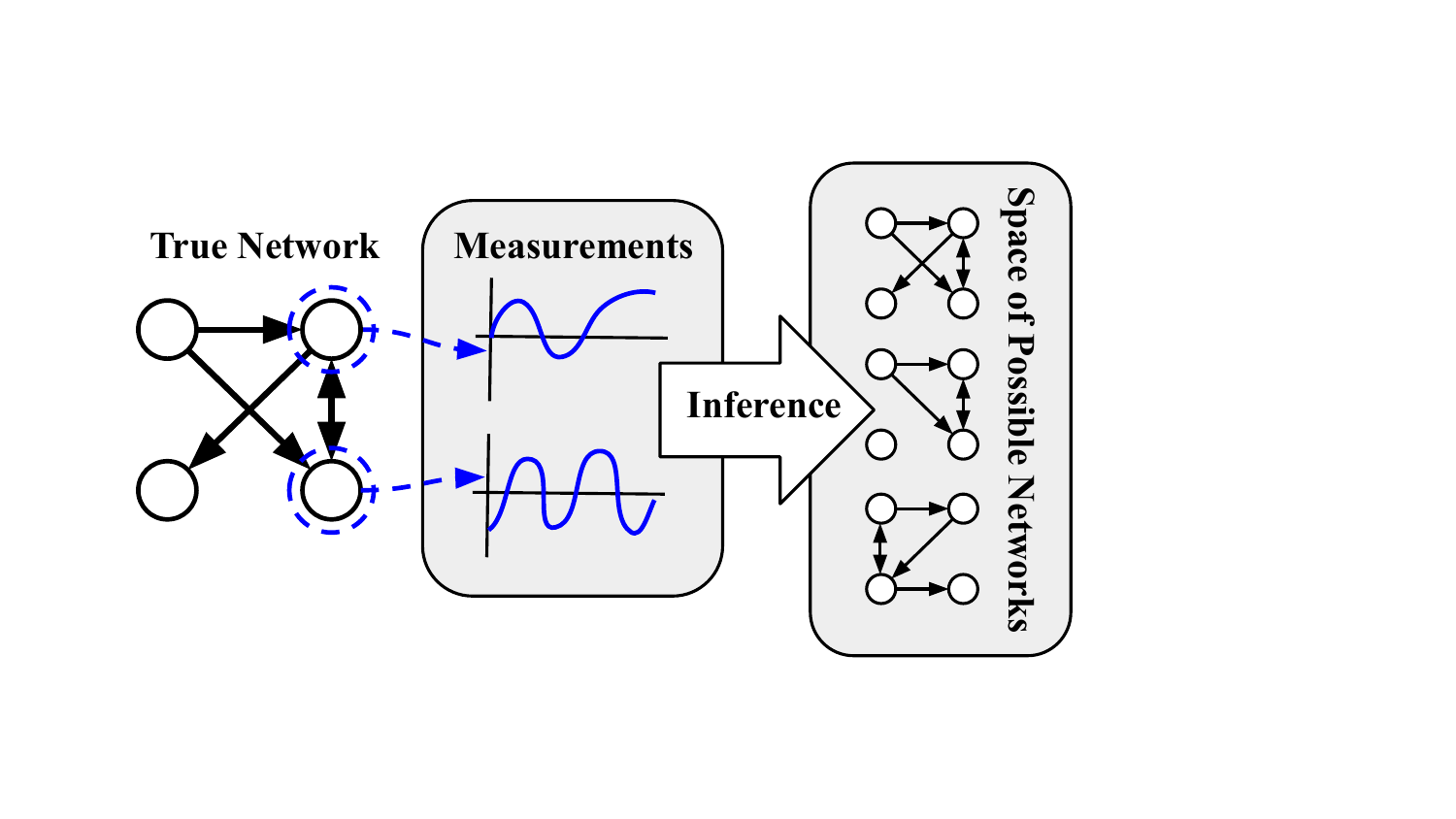}
      \caption{Given some network and measurement scheme, we determine the set of networks that generate identical or similar measurements to the original network.}
      \label{fig:overview}
   \end{figure}

\IEEEPARstart{I}{nferring} relationships between nodes in a network from their time-series measurements is relevant to a variety of engineering and scientific applications \cite{STEPANIANTS_2020, BELAUSTEGUI_2024, MONTANARI_2020, YU_2007, CASTI_2023}. 
This is particularly pertinent to the field of neuroscience, where there is a concerted effort to reconcile physical connectivity (i.e., the \emph{connectome}, as measured by magnetic resonance imaging (MRI) or microscopy) with observed time-series activity (as measured by functional MRI or electrophysiology) of brain regions, neural populations, and individual neurons \cite{NEWMAN_2018, GU_2015}. 
Various inference methods have been proposed, but they typically result in differing predictions \cite{STEPANIANTS_2020}. Specifically, given nodal time-series measurements, different methods infer different networks; these inferred networks are consistent with the measurements but often inconsistent with each other. 
This is due to the limitation that multiple networks can lead to indistinguishable functional behavior \cite{GILL_2026_MPC, MARDER_2011, LI_2025, GILL_2025}. 
Addressing the inference problem requires us to acknowledge and characterize this limitation, which is the goal of this paper.
Specifically, given some network and measurement scheme, we are interested in determining \textit{all} other networks that generate identical or similar measurements to this network (Fig. \ref{fig:overview}).

\paragraph*{Related Work} 
A widely-used concept in neuroscience is \emph{functional connectivity}, in which an edge between two nodes (e.g., brain regions) is deemed present if the nodes' time-series activity are correlated \cite{FRISTON_2003, NEWMAN_2018}. 
However, correlation is not sufficient for determining whether the nodes have a causal relationship; \cite{SUGIHARA_2012} provides an elegant counterexample. 
A variety of methods have been proposed to determine causal relationships between nodal time-series such as Granger causality and dynamic causal modeling \cite{STEPANIANTS_2020, FRISTON_2003}. 
However, all methods inherently face the aforementioned challenge: that many networks can lead to the same observed measurements.

This challenge is related to the problem of \emph{identifiability} from systems theory literature.
The study of parameter identifiability typically employs an input-output view, where the aim is to determine all parameters of a system based on a particular input and measured output \cite{GREWAL_1976, DISTEFANO_1980}. 
In recent years, these results have been extended to networked linear dynamical systems \cite{WEERTS_2018}; additional work explores the impact of partial observation on identifiability \cite{HENDRICKX_2019, BAZANELLA_network_2019}.
However, existing work focuses on providing binary conditions on identifiability; when a parameter is unidentifiable, it does not explicitly construct the set of consistent parameters.
Moreover, existing work typically makes engineering-centric assumptions, e.g., assuming that we can excite and measure all or most nodes with known perturbations \cite{STEPANIANTS_2020}. 
This is clearly infeasible in the neuroscience setting, where in most cases even single perturbations are infeasible or prohibitively costly; additionally, the number of nodes typically exceeds the number of available measurement channels.

\paragraph*{Contributions}
Given a linear dynamical system, we characterize the set of other systems that generate identical or similar measurements.
We also analyze how this affects inference of the network underlying the dynamical system.
Specifically, we make the following contributions:
\begin{enumerate}
    \item We establish a necessary and sufficient condition (Theorem \ref{thm:identical}) under which two linear systems to generate identical measurements. This provides an explicit algebraic characterization of the set of interest.
    \item We define the \textit{minimal-overlap network}, i.e., the network most dissimilar to the original network that satisfies the condition from 1). This network illustrates the extent to which an inferred network can differ from the original while generating identical measurements. We propose a linear program (LP) to compute this network, and also derive a condition (Theorem \ref{thm:equiv_1_2}) under which this LP admits a closed-form solution.
    \item We establish a sufficient condition (Theorem \ref{thm:close_obsv}) under which two  linear systems generate similar (i.e., $\epsilon$-close) measurements; this is useful in the case where measurements have $\epsilon$-bounded noise.
    \item We propose a nonconvex optimization program to compute the minimal-overlap network that generates similar measurements as the original network. We provide a sequential convex programming technique to solve this optimization and compute the network.
\end{enumerate}

A preliminary conference version of this work appeared in \cite{GILL_2026_ConfVers}, which focused on the case with exactly identical measurements (i.e., contributions 1) and 2)), and provided preliminary theory for contribution 3), which concerns networks with $\epsilon$-close measurements.
The present paper completes the analysis for networks with $\epsilon$-close measurements by providing a program that computes the minimal-overlap network in this scenario.
This is particularly important as practical environments inevitably involve noisy data, which preclude direct application of results from contributions 1) and 2); we include a number of clarifying comments on the ways in which the exact and approximate cases differ.
In addition to this contribution, we also show that our results are applicable to systems with inputs, and illustrate that key system properties (e.g., controllability) are not guaranteed to be preserved across all networks that yield the same measurements.

The remainder of the paper proceeds as follows. 
We first provide conditions under which two systems generate identical measurements (Section \ref{sec:identical}). 
We then provide a formulation to solve for the minimal-overlap network and discuss some properties of the solution (Section \ref{sec:min_similar}). 
We extend our analysis to the case with $\epsilon$-close measurements (Section \ref{sec:close_obs}). 
Finally, we illustrate the implication of our results via a series of numerical simulations on random network models (Section \ref{sec:simulations}) and provide concluding remarks (Section \ref{sec:conclusion}).

\paragraph*{Notation}
$A_{ij}$ denotes the element in the $i$-th row and $j$-th column of matrix $A$.
The $\ell_{p}$ norm of a vector is denoted by $\| \cdot \|_p$, and the $\mathcal{L}_2$ norm of a signal is denoted as $\| \cdot \|_{\mathcal{L}_2}$. 
The element-wise (Hadamard) and Kronecker product are denoted by $\odot$ and $\otimes$, respectively. 
Let $|\cdot |$ and $\sgn(\cdot)$ be the absolute value and sign function which are applied element-wise. 
Let $\mathcal{N}(\cdot)$ and $\mathcal{R}(\cdot)$ correspond to the nullspace and range of a matrix. 
Let $\text{diag}(\cdot)$ $\big(\text{blkdiag}(\cdot)\big)$ be a diagonal (block diagonal) matrix formed from the elements of its argument.

\section{Conditions for Identical Measurements}\label{sec:identical}
Consider the following linear dynamical system:
\begin{equation}\label{sys:orig}\Sigma : \begin{cases}
    \dx(t) = Ax(t), & x(0) = x_0\\
    y(t) = Cx(t)
\end{cases}
\end{equation}
where $A \in \mathbb{R}^{n\times n}$ is the state matrix, $x(t) \in \mathbb{R}^n$ denotes the states, and $y(t) \in \mathbb{R}^p$ is a linear measurement of the states through observation matrix $C \in \mathbb{R}^{p\times n}$. 
When these dynamics are generated by a network, we interpret $A$ as the weighted adjacency matrix of the network and $x(t)$ are the nodal states at time $t$.
We study the conditions under which a perturbed system,
\begin{equation}\label{sys:perturbed}
    \tilde{\Sigma} : \begin{cases}
    \dot{\tilde{x}}(t) = (A+\Delta)\tilde{x}(t), & \tilde{x}(0) = x_0\\
    \tilde{y}(t) = C\tilde{x}(t) ,
\end{cases}
\end{equation}
yields identical measurements to the original system. Here, the perturbed system evolves under $A + \Delta$, where $\Delta$ is a perturbation to the original system matrix. We note that although all subsequent analysis is performed in continuous time, the results presented apply equivalently for discrete time. 
\begin{definition}
    The measurements of the original system \eqref{sys:orig} and the perturbed system \eqref{sys:perturbed} are \textit{indistinguishable} if $\forall x_0 \in \mathbb{R}^n$, $y(t) = \tilde{y}(t)~~\forall t \geq 0$.
\end{definition}

We now provide a result on indistinguishability.

\begin{lemma}\label{lem:equiv}
    Measurements of systems \eqref{sys:orig} and \eqref{sys:perturbed} are indistinguishable if and only if $CA^k = C(A+\Delta)^k~~\forall k \in \mathbb{Z}_{\geq 0}$. 
\end{lemma}
\begin{proof}
    Let $y(t)$ and $\tilde{y}(t)$ denote the measurements of \eqref{sys:orig} and \eqref{sys:perturbed} respectively. For necessity $(\Rightarrow)$, assume the measurements are indistinguishable. Then, for all $x_0 \in \mathbb{R}^n$ and $t \geq 0$,  
    \begin{equation}
        y(t) - \tilde{y}(t)= C(e^{At} - e^{(A+\Delta)t})x_0 = 0. 
    \end{equation}
    Since this must hold for all $x_0$, we require
    \begin{equation}
        C(e^{At} - e^{(A+\Delta)t})= \sum_{k=0}^\infty C(A^k - (A+\Delta)^k)\frac{t^k}{k!} = 0
    \end{equation}
     for all $t \geq 0$. Specifically, at time $t = 0$, the derivatives and function values must be equal:
    \begin{equation}\label{eq:equiv_cond}
    \begin{aligned}
        \frac{d^j}{dt^j}\left(\sum_{k=0}^\infty C(A^k - (A+\Delta)^k)\frac{t^k}{k!}\right)\Bigr|_{t = 0} = 0 ~~\forall j \in \mathbb{Z}_{\geq 0} &\ \\ \Leftrightarrow 
        CA^k = C(A+\Delta)^k ~~\forall k \in \mathbb{Z}_{\geq 0} &\
        \end{aligned}
    \end{equation}
    which gives the desired result.
    Now to establish sufficiency $(\Leftarrow )$, assume that $CA^k = C(A+\Delta)^k ~~\forall k \in \mathbb{Z}_{\geq 0}$. Then, for all $x_0$ and $t \geq 0$, we have
    \begin{equation} \begin{split}
        y(t) = \sum_{k=0}^\infty CA^k \frac{x_0t^k}{k!} = \sum_{k=0}^\infty C(A+\Delta)^k \frac{x_0t^k}{k!} = \tilde{y}(t),
        \end{split}
    \end{equation}
    which concludes the proof.
\end{proof}
The following corollary shows that we only require equivalence up to the $n$-th power. 
\begin{corollary}\label{cor:C-H}
    Measurements of systems \eqref{sys:orig} and \eqref{sys:perturbed} are indistinguishable if and only if $CA^k = C(A+\Delta)^k$ for $k = 0, \cdots ,n$. 
\end{corollary}
\begin{proof}
    This corollary is a direct consequence of the Cayley-Hamilton Theorem. From Lemma \ref{lem:equiv}, $y(t) = \tilde{y}(t)~~\forall x_0 \in \mathbb{R}^n, ~\forall t\geq 0 \Leftrightarrow CA^k = C(A+\Delta)^k ~~\forall k \in \mathbb{Z}_{\geq 0}$. In particular, for $k = 0, \cdots , n$
    \begin{multline*}
            \begin{aligned}
        CA &= C(A + \Delta)  \Rightarrow C\Delta = 0 \\
        CA^2 &= C(A+\Delta)^2 = CA(A+\Delta) \Rightarrow CA\Delta = 0 \\
        &~~\vdots \\
        CA^n &= CA^{n-1}(A+\Delta) \Rightarrow CA^{n-1}\Delta = 0 .
    \end{aligned}
    \end{multline*}
    Hence, $CA^k\Delta = 0$ for $k = 0, \cdots, n-1$. For all $k \geq n$, we can apply the Cayley-Hamilton theorem to express $CA^k\Delta$ as a linear combination of its lower powers, i.e., $CA^k\Delta = \sum_{m=0}^{n-1}\alpha_mCA^m\Delta$ for some $\alpha_m \in \mathbb{R}$ that are related to the coefficients of the characteristic polynomial of $A$. By the above analysis, all terms in this sum are equal to zero. Thus, we may conclude that $CA^k\Delta = 0 \quad \forall k\geq 0$.  
\end{proof}

The results of Lemma \ref{lem:equiv} and Corollary \ref{cor:C-H} allow us to relate indistinguishability of \eqref{sys:orig} and \eqref{sys:perturbed} to observability of \eqref{sys:orig}. 

\begin{theorem}\label{thm:identical}
    Let $\Ob$ be the observability matrix of the original system \eqref{sys:orig}.
    Measurements of \eqref{sys:orig} and \eqref{sys:perturbed} will be indistinguishable if and only if $\Ob \Delta = 0$.  
\end{theorem}

\begin{proof}
     From Corollary \ref{cor:C-H} we know that 
     $ y(t) = \tilde{y}(t)~~\forall x_0 \in \mathbb{R}^n, ~ \forall t\geq 0 \Leftrightarrow
        CA^k = C(A+\Delta)^k  \text{ for } k = 0, \cdots, n$.
      For $ k = 1 $ we see that this condition is satisfied if $C\Delta = 0$; for $k = 2$ we require $CA\Delta = 0$. Repeated evaluation establishes
    \begin{equation}
        \begin{bmatrix}
            C^\top &
            (CA)^\top &
            \dots &
            (CA^{n-1})^\top
        \end{bmatrix}^\top \Delta = \Ob \Delta = 0, 
    \end{equation}
    which concludes the proof. 
\end{proof}

\begin{remark}\label{rem:col-wise}
     Theorem \ref{thm:identical} is a column-wise constraint on perturbation matrix $\Delta$. This implies that if we want to choose $\Delta$ so that systems \eqref{sys:orig} and \eqref{sys:perturbed} are indistinguishable, we can choose its columns independently of one another. In other words, we can modify outgoing edges from each node independently.
\end{remark}

From Theorem \ref{thm:identical}, it is easy to see that if \eqref{sys:orig} and \eqref{sys:perturbed} are indistinguishable, then their observability matrices and Gramians (for stable systems) will be identical. We now extend these results to systems with inputs.

\begin{corollary}
    Let $B \in \mathbb{R}^{n\times m }$ be an input matrix. 
    Consider the systems
    \begin{equation}\label{sys:orig_driven}\Sigma_{\mathrm{input}} : \begin{cases}
    \dx(t) = Ax(t) + Bu(t), & x(0) = x_0\\
    y(t) = Cx(t) ,
\end{cases}
\end{equation}
and 
\begin{equation}\label{sys:perturbed_driven}
    \tilde{\Sigma}_{\mathrm{input}} : \begin{cases}
    \dot{\tilde{x}}(t) = (A+\Delta)\tilde{x}(t) + Bu(t), & \tilde{x}(0) = x_0\\
    \tilde{y}(t) = C\tilde{x}(t),
\end{cases}
\end{equation}
which share the same input $u(t)$. For any input, these systems are indistinguishable if and only if $\Ob \Delta = 0$. 
\end{corollary}
\begin{proof}
    We first establish necessity ($ \Rightarrow $). Assume the systems \eqref{sys:orig_driven} and \eqref{sys:perturbed_driven} are indistinguishable. Since the claim must hold for any input $u(t)$, it must hold for the case $u(t) = 0$. For this case we can invoke Theorem \ref{thm:identical} and establish the result. Now for sufficiency ($\Leftarrow $), assume that $\Ob \Delta = 0$. From the proof of Lemma \ref{lem:equiv}, we established that this is equivalent to 
    \begin{equation}
        Ce^{At} = Ce^{(A+\Delta)t} ~ \forall t \geq 0.
    \end{equation}
    Writing out the state transition formula leads to the result:
    \begin{equation}
        \begin{aligned}
         y(t) &= Ce^{At}x_0   + \int_0^t Ce^{A(t-\tau)} Bu(\tau)d\tau\\
         & =  Ce^{(A+\Delta)t}x_0   + \int_0^t Ce^{(A+\Delta)(t-\tau)} Bu(\tau)d\tau = \tilde{y}(t) .
        \end{aligned}
    \end{equation}
\end{proof}
\begin{remark}\label{rem: could work with driven}
    In the remainder of the paper we work with \eqref{sys:orig} and \eqref{sys:perturbed}. The results that follow equivalently apply to \eqref{sys:orig_driven} and \eqref{sys:perturbed_driven} for a known input $u(t)$.  
\end{remark}
Another consequence of Theorem \ref{thm:identical} is that even if two systems yield identical measurements, they need not have the same properties. For example, consider the following system:
\begin{equation}
    \begin{cases}
\dx(t) =  \underbrace{\begin{bmatrix}
        1& 1 \\
        0 & 1
    \end{bmatrix}}_{A}x(t) +  \underbrace{\begin{bmatrix}
        1 \\
        1
    \end{bmatrix}}_{B}u(t) 
    
    \\ y(t) =  \underbrace{\begin{bmatrix}
        0& 1
    \end{bmatrix}}_Cx(t) .
\end{cases}
\end{equation}
Notice that the pair $(A, B)$ is controllable, and that the unobservable subspace is spanned by the vector 
\begin{equation}
    \begin{bmatrix}
        -1 \\ 0
    \end{bmatrix}.
\end{equation}
Now consider the perturbed system with
\begin{equation}
A + \Delta =     \begin{bmatrix}
        0 & 1\\
        0 & 1
    \end{bmatrix}.
\end{equation}
This system generates identical measurements as the original, since $\Ob\Delta = 0$; however, the pair $(A+ \Delta, B)$ is not controllable. 
This simple example illustrates that controllability is not guaranteed across all systems that yield identical observations.\footnote{Observability is always trivially equivalent between the two systems as $\Ob = \tilde{\Ob}$ which follows from Corollary \ref{cor:C-H}.}
Revisiting our motivating application in network neuroscience, controllability of brain networks is a frequently studied topic \cite{GU_2015}. 
Our results indicate that caution must be taken when claiming controllability if the network was inferred based on partial measurements of the state and multiple networks are consistent with these measurements.

From Theorem \ref{thm:identical}, we see that the set of indistinguishable system matrices (i.e., networks) can be written as
\begin{equation}
    \mathcal{A} = \{A+\Delta : \Ob \Delta = 0  \}.
\end{equation} 
This set defines a linear subspace for $\Delta$.
Thus, when the observability matrix is rank-deficient (i.e., the system is unobservable), infinitely many indistinguishable networks exist.
However, it is often the case that we are only interested in the underlying connection \textit{structure} of the network; that is, we are interested in edge presence or absence, not precise edge weights.
Precisely speaking, we refer to networks as \textit{structurally dissimilar} if they do not share the same unweighted adjacency matrix.
In general, a network with $n$ nodes can have at most $2^{n^2}$ structurally dissimilar networks (i.e., the total number of possible unweighted adjacency matrices). 
In our case, we are interested in the number of structurally dissimilar networks present in $\mathcal{A}$.
We first present an illustrative example with $n=4$. Here, there are a total of $2^{16} = 65536$ possible structurally dissimilar networks.
Consider the following network and measurement scheme (see Fig. \ref{fig:identical_examples} (Left)):
\begin{equation} \label{eq:example}
    A = \begin{bmatrix}
        1 & 1 & 1 & 0 \\
        0 & 1 & 1 & 0 \\
        1 & 0 & 0 & 0 \\
        0 & 1 & 1 & 1
    \end{bmatrix}, ~~ C = \begin{bmatrix}
        1 & 0 & 0 & 0 
    \end{bmatrix}.
\end{equation}
where
\begin{equation}
    \mathcal{N}(\Ob)=  \text{span}\bigl\{\begin{bmatrix}
        0 & -1 & 1 & 0 
    \end{bmatrix}^\top, \begin{bmatrix}
        0& 0 & 0 & 1
    \end{bmatrix}^\top \bigr\}.
\end{equation}

Consider the first column of $A$, which can be modified by adding a linear combination of vectors in $\mathcal{N}(\Ob)$ into:
\begin{equation}\label{eq:possible_col}
    \begin{bmatrix}
        1 \\ 1 \\ 0 \\ 0
    \end{bmatrix}, \begin{bmatrix}
        1 \\ 1 \\ 0 \\ 1
    \end{bmatrix},
    \begin{bmatrix}
        1 \\ 2 \\ -1 \\ 0
    \end{bmatrix},
    \begin{bmatrix}
        1 \\ 2 \\ -1 \\ 1
    \end{bmatrix},
    \begin{bmatrix}
        1 \\ 0 \\ 1 \\ 1
    \end{bmatrix}.
\end{equation}
Other values are possible; we have shown five values that represent all possible structures. Notice that edge $A_{11} = 1$ is present in all structures in $\mathcal{A}$. In fact, all incoming edges into node 1 (i.e., $A_{1j} ~ \forall j$) cannot be altered. This motivates the following formalization:

\begin{definition}
    Let $\Phi$ be a matrix whose columns form a basis for $\mathcal{N}(\Ob)$; let $e_i$ be a standard basis vector.
    An edge encoded in $A_{ij}$ is \textit{structurally essential} if 
    \begin{equation}
        \Phi^\top e_i = 0.
    \end{equation}
    
\end{definition}
In our example, all edges in $A_{1j}$ are structurally essential and cannot be altered without changing measured outputs. 

\begin{definition}
    An edge encoded in $A_{ij}$ is \textit{structurally decoupled} from all other edges if $\exists v$ such that
    \begin{equation}
        \Phi v = e_i.
    \end{equation}
    We refer to edges that are not structurally decoupled as being \textit{structurally coupled} to some other edges. 
\end{definition}

In our example, edge $A_{41}$ is structurally decoupled from all other edges; we can freely remove or add this edge without influencing measurements. 
We also have several structurally coupled edges.
For instance, \eqref{eq:possible_col} shows that there is no way to simultaneously remove both $A_{21}$ and $A_{31}$.
Similar analysis on the 4th column of $A$ shows that edges $A_{24}$ and $A_{34}$ must both be present or both be absent.
Overall, the number of structurally dissimilar networks in $\mathcal{A}$ can be found by adding all possible combinations of the vectors that span $\mathcal{N}(\Ob)$.
In this example, there are $6^3 \times 4 = 864$ structurally dissimilar networks in $\mathcal{A}$. 
Enumerating these networks for larger systems can become unwieldy; this motivates the development of aggregate characterizations of $\mathcal{A}$.


\section{Minimizing Edge Overlap}\label{sec:min_similar}

We now study an aggregate characterization of $\mathcal{A}$.
Specifically, given original system \eqref{sys:orig} with state matrix $A$, we seek the network in $\mathcal{A}$ that is, roughly speaking, most dissimilar to $A$.
We do so by choosing $\Delta$ so that $A+\Delta \in \mathcal{A}$, and as many edges in $A$ are removed as possible.
Edges that were not present in $A$ are allowed to be added freely.
We note that finding the true most-dissimilar network is an ill-posed problem, as attempting to maximize edges that were not present in $A$ could lead to an unbounded objective if an edge is structurally decoupled.  
We refer to the network encoded by $A + \Delta$ as the \textit{minimal-overlap network}.
This ``worst-case" network tells us, for a given system \eqref{sys:orig}, how wrong we can be when inferring edge presence (or absence) from measurements.

We now propose a program to compute the perturbation $\Delta$ corresponding to the minimal-overlap network:
\begin{equation} \label{eq:min_l1}
    \begin{aligned}
        \min_{\Delta} &\ \|\text{vec}( Z \odot (A+\Delta))\|_{1}\\
        \textrm{s.t.} &\ \Ob \Delta = 0.
    \end{aligned}
\end{equation}
Here, a binary matrix $Z \in \{0, 1\}^{n\times n}$ is defined such that $Z_{ij} = 1$ if $A_{ij} \neq 0$ and $Z_{ij} = 0$ otherwise. 
The element-wise product of $Z$ and $A+\Delta$ alongside the use of an $\ell_1$ norm encourages the solution of \eqref{eq:min_l1} to remove edges that exist in $A$.
Since we do not penalize adding new edges that are not accounted for in $Z$, they may be present in the resulting network $A+
\Delta$, especially if the edges present in $A$ are structurally coupled to edges that are not present. 

The constraint in \eqref{eq:min_l1} ensures that $A + \Delta \in \mathcal{A}$.
We now parameterize this constraint.
Specifically, let $\text{rank}(\Ob) = r$. Then, $\dim(\mathcal{N}(\Ob)) = n-r$ and we can define, as before, $\Phi \in \mathbb{R}^{n\times (n-r)}$ such that the columns of $\Phi$ form a basis for $\mathcal{N}(\Ob)$. Parameterizing $\Delta = \Phi V$ where $V \in \mathbb{R}^{(n-r)\times n}$, we can rewrite  \eqref{eq:min_l1} as the unconstrained program 
\begin{equation} \label{eq:min_l1_unconstrained}
    \begin{aligned}
        \min_{V} &\ \| \text{vec}(A+Z\odot(\Phi V))\|_{1}.\\
    \end{aligned}
\end{equation}
Introducing $a = \text{vec}(A) \in \mathbb{R}^{n^2}$, $v = \text{vec}(V)\in \mathbb{R}^{n(n-r)}$,  $z = \text{vec}(Z)\in \mathbb{R}^{n^2}$, and $\Gamma = \text{diag}(z)(I_n\otimes \Phi) \in \mathbb{R}^{n^2\times n(n-r)}$
we write the vectorized version of \eqref{eq:min_l1_unconstrained} as
\begin{equation}\label{eq:min_l1_unconstrained_vec}
    \text{vec}(A+Z\odot(\Phi V)) = a + \Gamma v.
\end{equation}
Then, rewriting \eqref{eq:min_l1_unconstrained_vec} in its epigraph form, \cite{BOYD__2004} we arrive at a linear program (LP):

\begin{equation} \label{eq:LP}
    \begin{aligned}
        \min_{t, v} &\ \mathds{1}^\top t\\
        \textrm{s.t.}&\ -t \leq a + \Gamma v \leq t.
    \end{aligned}
\end{equation}


Problem \eqref{eq:LP} can be readily solved with LP solvers. We now provide conditions under which this problem admits a closed-form solution; this provides better intuition about the problem and is also advantageous for the analysis of very large networks (which translates to solving very large LPs). 

\subsection{Equivalence of the $\ell_{1}$ and $\ell_{2}$ Programs}

Consider the program given in \eqref{eq:min_l1_unconstrained}; we now relax it to instead minimize the $\ell_2$ norm:
\begin{equation} \label{eq:min_l2}
    \begin{aligned}
        \min_{V} &\ \frac{1}{2}\| \text{vec}(A+Z\odot(\Phi V))\|_2^2.
    \end{aligned}
\end{equation}
This problem is convex; to find the optimal solution, we take the gradient of the objective and set it to zero:

\begin{equation}\label{eq:opt_l2}
    \Phi^\top(A + Z\odot(\Phi V^*)) = 0.
\end{equation}
We then vectorize \eqref{eq:opt_l2} to arrive at the linear equation 
\begin{equation}
    (I_n\otimes\Phi^\top)(a + \Gamma v^*) = 0.
\end{equation} 
which generally admits a closed-form solution for $v^*$. 
This can be used to construct $V^*$, a minimizer of \eqref{eq:min_l2}. 
We now provide a sufficient condition under which $V^*$ is also a minimizer of \eqref{eq:min_l1_unconstrained} and can therefore be used to determine $\Delta^*$ the minimizer of \eqref{eq:min_l1}.  

\begin{theorem}\label{thm:equiv_1_2}
Let $V^*$ be a minimizer of \eqref{eq:min_l2}. It is also a minimizer of  \eqref{eq:min_l1_unconstrained} if \begin{equation} \label{eq:Thm2_minimizer_condition}
    \Phi^\top(Z\odot \sgn(A + Z\odot (\Phi V^*))) = 0.
\end{equation} 
\end{theorem}

\begin{proof}
    Let $v^* = \text{vec}(V^*)$ where $V^*$ is a minimizer of \eqref{eq:min_l2}. Assume that $V^*$ satisfies \eqref{eq:Thm2_minimizer_condition}.
    Recall that the programs \eqref{eq:min_l1}, \eqref{eq:min_l1_unconstrained} and \eqref{eq:LP} are equivalent. We now show that for an appropriate choice of $(v^*, t^*, \lambda^*)$, where $\lambda^* =  \begin{bmatrix}
        {\lambda_1^*}^\top & {\lambda_2^*}^\top
    \end{bmatrix}^\top$ are the Lagrange multipliers associated with the constraints in \eqref{eq:LP}, the Karush-Kuhn-Tucker (KKT) conditions for \eqref{eq:LP} are satisfied. 
    We select 
    \begin{equation}t^* = |a + \Gamma v^*|.\end{equation}
    If $[\sgn(a + \Gamma v^*)]_i = 1$ select
    \begin{equation}
        \lambda_{1,i}^* = 1 \quad \textrm{and} \quad  \lambda_{2,i}^* = 0,
    \end{equation}
    if $[\sgn(a + \Gamma v^*)]_i = -1$ select
    \begin{equation}
        \lambda_{1,i}^* = 0 \quad \textrm{and} \quad  \lambda_{2,i}^* = 1.
    \end{equation}
     Lastly, if $[\sgn(a + \Gamma v^*)]_i = 0$ choose
     \begin{equation}
         \lambda_{1,i}^* = 1/2 = \lambda_{2,i}^*.
     \end{equation}
     With these choices $\lambda_1^* - \lambda_2^* = \sgn(a + \Gamma v^*)$. 
    The Lagrangian of \eqref{eq:LP} is
    \begin{multline}
        \mathcal{L}(v,t,\lambda) = \mathds{1}^\top t +  \lambda^\top \left(\begin{bmatrix}
            \Gamma & -I_{n^2} \\
            -\Gamma & -I_{n^2}
        \end{bmatrix}\begin{bmatrix}
            v \\ t
        \end{bmatrix} + \begin{bmatrix}
            a \\ -a
        \end{bmatrix}\right).
    \end{multline}
The corresponding KKT conditions are:

      \begin{subequations}
        \begin{align}
            \begin{bmatrix}
                0 \\ \mathds{1}
            \end{bmatrix} + \begin{bmatrix}
            \Gamma ^\top& -\Gamma^\top \\
            -I_{n^2} & -I_{n^2}
        \end{bmatrix}\lambda^* = 0 \label{eq:stationarity}\\
        \begin{bmatrix}
            \Gamma & -I_{n^2} \\
            -\Gamma & -I_{n^2}
        \end{bmatrix}\begin{bmatrix}
            v^* \\ t^*
        \end{bmatrix} + \begin{bmatrix}
            a \\ -a
        \end{bmatrix} \leq 0 \label{eq:feasibility}\\
        \lambda^* \geq 0 \label{eq:geq}\\
        \text{diag}(\lambda^*)\left(\begin{bmatrix}
            \Gamma & -I_{n^2} \\
            -\Gamma & -I_{n^2}
        \end{bmatrix}\begin{bmatrix}
            v^* \\ t^*
        \end{bmatrix} + \begin{bmatrix}
            a \\ -a
        \end{bmatrix}\right) = 0. \label{eq:comp_slack}
        \end{align}
    \end{subequations}
    With $t^*$ as chosen, the feasibility condition \eqref{eq:feasibility} is satisfied. Moreover, \eqref{eq:geq} is satisfied by our choice of $\lambda^*$. It remains to check \eqref{eq:stationarity} and \eqref{eq:comp_slack}. From the stationarity of the Lagrangian \eqref{eq:stationarity} we have that $\lambda_1^* + \lambda_2^* = \mathds{1}$ which is also satisfied from our choice of $\lambda^*$. 
    Rewriting \eqref{eq:comp_slack} as\begin{equation}\label{eq:broken_slack}\begin{split}
        \text{diag}(\lambda_1^*)(a + \Gamma v^* - |a + \Gamma v^*|) = 0  \\
        \text{diag}(\lambda_2^*)(-(a + \Gamma v^*) - |a + \Gamma v^*|)= 0, \end{split}
    \end{equation}
    adding and subtracting these equations to each other we have 
    \begin{equation}\begin{split}
    \text{diag}(\lambda_1^* - \lambda_2^*)(a + \Gamma v^*) = |a + \Gamma v^*| \\
    \text{diag}(\lambda_1^* - \lambda_2^*)|a + \Gamma v^*| = a + \Gamma v^*. \end{split}
\end{equation}
Since $\lambda_1^* - \lambda_2^* = \sgn(a + \Gamma v^*)$ these equations are satisfied, and thus \eqref{eq:comp_slack} is satisfied.
Lastly, we must consider the first $n(n-r)$ rows of the stationarity of the Lagrangian \eqref{eq:stationarity} 
\begin{equation}
    \Gamma ^\top(\lambda_1^*-\lambda_2^*) = \Gamma ^\top\sgn(a + \Gamma v^*)  = 0.
\end{equation}
This is exactly the vectorized form of \eqref{eq:Thm2_minimizer_condition}
and thus is satisfied by assumption; this concludes the proof. 
\end{proof}

\subsection{Illustrative Example}

\begin{figure}[thpb]      
      \centering
      \begin{minipage}{0.6\linewidth}
      \centering
          \includegraphics[clip, trim=1.27cm 4.5cm 14.3cm 4.5cm, scale = 0.45]{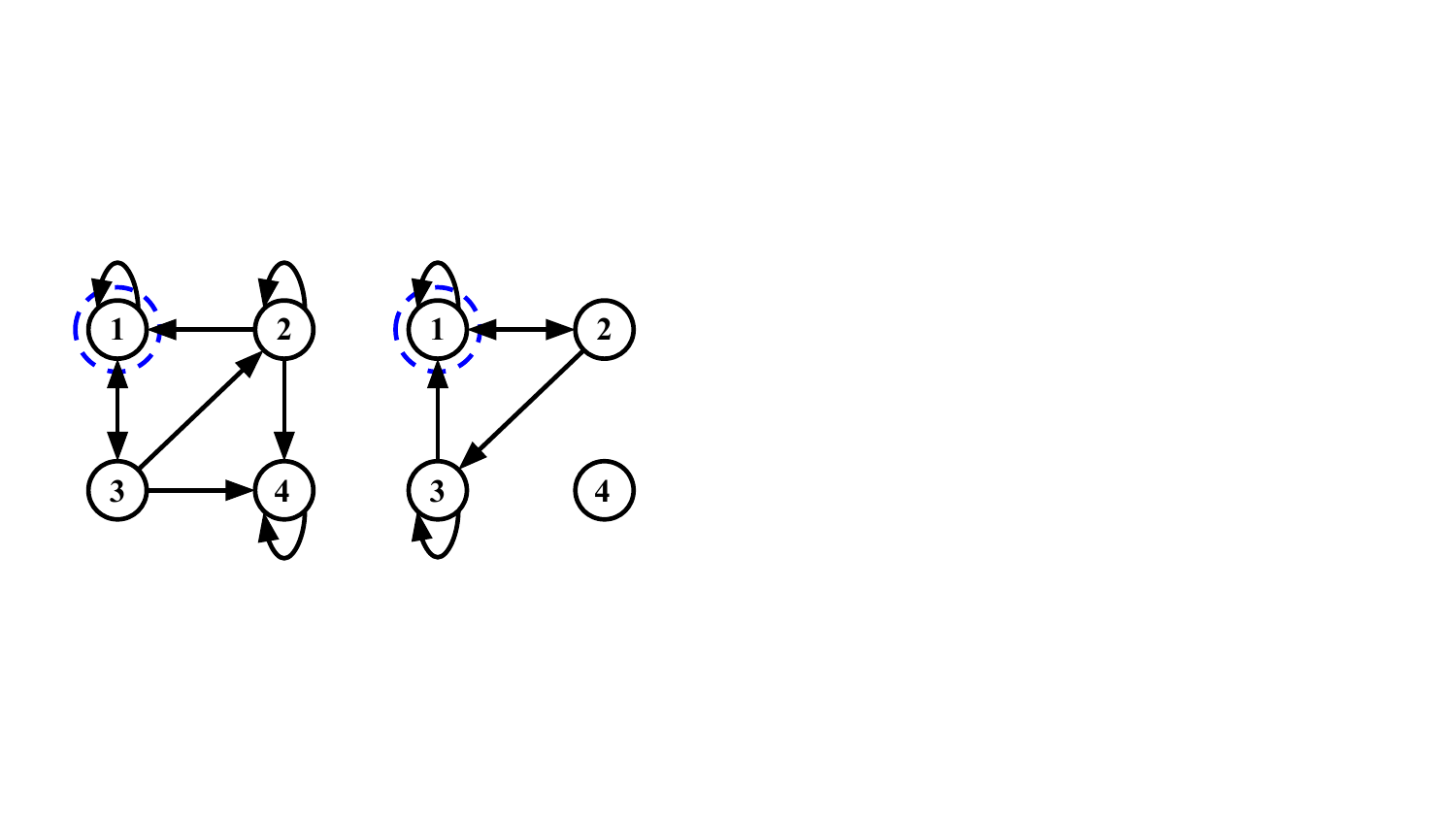}
      \end{minipage}\hfill
      \begin{minipage}{0.4\linewidth}
            \caption{(Left) Network described by \eqref{eq:example}. (Right) The minimal-overlap network exhibiting identical measurements as the original network. Blue dashed circles indicate measured nodes.}\label{fig:identical_examples}
      \end{minipage}
   \end{figure}

We now revisit our illustrative example \eqref{eq:example}.
The original network is shown in Fig.~\ref{fig:identical_examples} (Left).
The minimal-overlap network is shown in Fig.~\ref{fig:identical_examples} (Right); by construction, this network exhibits identical measurements as the original network.
In this example, the condition in Theorem \ref{thm:equiv_1_2} is satisfied, so it suffices to solve equation \eqref{eq:opt_l2} to find the minimal-overlap network; no LP solver is required.

Not counting nodal self-dynamics (i.e., diagonal entries of $A$), the two networks have only two edges in common; these are exactly the two structurally essential edges $A_{11}$ and $A_{12}$.
Since all edges ($A_{4j}$) into node 4 are structurally decoupled, they are entirely removed in the minimal-overlap network.
Notice that since nodes 2 and 3 influence the dynamics of node 1, the minimal-overlap network  essentially permutes the role of nodes 2 and 3 compared to the original network.
 
This example illustrate a few key points.
First, edges connected to nodes that do not influence measured nodes can be removed from the network. Second, the relationship between unmeasured but influential nodes can be changed by a simple permutation of their labels.

\section{Networks with $\epsilon$-Close Measurements}\label{sec:close_obs}
In practice, measurements are corrupted by noise, and running the same experiment twice will result in similar but non-identical measurements. 
We extend previous analysis to account for this: we characterize the set of networks which yield similar measurements to the original system. 
In other words, we seek alternative networks $A+ \Delta$ such that
\begin{equation} \label{eq:eps_bound}
    \| y(t) - \tilde{y}(t) \|_{\mathcal{L}_2} < \epsilon 
\end{equation}
for some $\epsilon > 0$. We first make the following assumption. 
\begin{assumption}\label{assump: hurwitz}
    The system matrices of systems \eqref{sys:orig} and \eqref{sys:perturbed}, i.e., $A$ and $A+\Delta$, are Hurwitz-stable.
\end{assumption}
Assumption \ref{assump: hurwitz} ensures that the corresponding observability Gramians are well-defined. In practice this assumption is necessary as unstable systems yield exponentially growing trajectories; it is not very meaningful to compare the ``closeness" of such trajectories.
We begin our analysis by considering the following augmented system (akin to \cite{PAPACHRISTODOULOU_2010, ANDERSON_2011})
\begin{equation}\label{sys:aug}
\begin{aligned}
\bar\Sigma &: \begin{cases}
    \dot{\bar x}(t) = \bar{A}\bar x(t), \hspace{4em} \bar x(0) = \begin{bmatrix}
        x_0^\top & x_0^\top
    \end{bmatrix}^\top\\
    e(t) = \bar{C}\bar x(t) = y(t) - \tilde{y}(t),
\end{cases} \\
    \bar{A} &= \text{blkdiag}(A, A+\Delta), ~~ \bar{C} = \begin{bmatrix}
        C & -C 
    \end{bmatrix}.
\end{aligned}
\end{equation}
Here, $\|e(t)\|_{\mathcal{L}_2}$ represents cumulative error between measurements of the original and perturbed systems; \eqref{eq:eps_bound} requires it to be less than $\epsilon$.
We now characterize alternative network representations $A+ \Delta$ that satisfy this constraint.

\begin{theorem}\label{thm:close_obsv} Let $x_0 \in \mathbb{R}^n$ be the initial state of original system \eqref{sys:orig}, and let $\bar{W}_o$ be the observability Gramian for augmented system \eqref{sys:aug}. Then, for any $\epsilon > 0$, if $\bar{W}_o \prec \frac{\epsilon^2}{2\| x_0\|^2_2}I$,  then $\| e(t)\|_{\mathcal{L}_2} < \epsilon$.
\end{theorem}
\begin{proof}
    Assume $\bar{W}_o \prec \frac{\epsilon^2}{2\| x_0\|^2_2}I$. Then,
    \begin{equation}\label{ew: gramian integral} \begin{split}
    \| e(t) \|_{\mathcal{L}_2}^2 & = \int_0^\infty e(t)^\top e(t)dt  \\ & = \int_0^\infty\bar{x}(0)^\top  e^{\bar A ^\top t} \bar{C}^\top \bar{C} e^{\bar A  t}\bar{x}(0)dt \\ &= \bar{x}(0)^\top \bar{W}_o\bar{x}(0).
    \end{split}
\end{equation}
By assumption, $\bar{x}(0)^\top \bar{W}_o\bar{x}(0) < \bar{x}(0)^\top \frac{\epsilon^2}{2\| x_0\|^2_2}I\bar{x}(0) = \epsilon^2$. Hence,
    $\| e(t) \|_{\mathcal{L}_2} < \epsilon.$
\end{proof}

\begin{remark}\label{rem: unobserved unstable}
    It suffices to ensure that the integral \eqref{ew: gramian integral} converges in order for Theorem \ref{thm:close_obsv} to hold.
    In other words, Assumption \ref{assump: hurwitz} can be relaxed to allow unstable modes which are unobservable for the augmented system \eqref{sys:aug}. However, in the subsequent discussion we rely on stability to ensure that the observability Gramian is the unique solution to the Lyapunov equation.
\end{remark}

Theorem \ref{thm:close_obsv} elucidates the relationship between $\bar{W}_o$, the observability Gramian of \eqref{sys:aug}, and how close the measurements of the two systems will be. 
Now, we leverage these insights to consider the minimal-overlap network that produces $\epsilon$-close (i.e., similar) measurements to the original network.
This is similar to Section \ref{sec:min_similar}; however, we no longer require identical measurements. We first establish the following definition. 

\begin{definition}
    We say that $\bar{W}_o$ is a \textit{feasible} observability Gramian if $\exists \Delta$ such that
    \begin{equation}\label{eq:lyap}
    \bar{W}_o\underbrace{\begin{bmatrix}
        A & 0 \\
        0 & A+ \Delta
    \end{bmatrix}}_{\bar{A}}+ \begin{bmatrix}
        A & 0 \\
        0 & A+ \Delta
    \end{bmatrix}^\top \bar{W}_o = - \bar{C}^\top \bar{C}.
    \end{equation}
\end{definition}

As a first step to understanding what kind of networks lead to similar observations, we explore a simple numerical example.
Consider the following state matrix and observation scheme:
\begin{equation}
A = \begin{bmatrix}
    -3 & 1 & 0 \\
    0 & -3 & 0 \\
    1 & 0 & -3
\end{bmatrix}, ~~ C = \begin{bmatrix}
    1 & 0 & 0 
\end{bmatrix}.   
\end{equation}

\begin{figure}[thpb]
      \centering
      \includegraphics{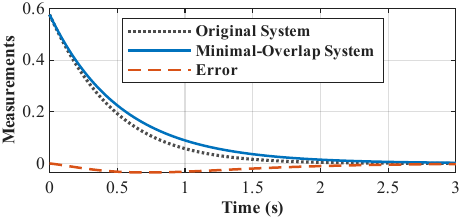}
      \caption{Measurements $y(t)$ (original system), $\tilde{y}(t)$ (minimal-overlap systems), and corresponding error $e(t)$ for the illustrative similar-measurement example. The two systems exhibit very similar measurements, as expected.}
      \label{fig:similar_obsv}
   \vspace{-1em}
   \end{figure}

\begin{figure}[thpb]      
      \centering
          \includegraphics[clip, trim=1.2cm 4.5cm 8.3cm 4cm, width = 0.8\linewidth]{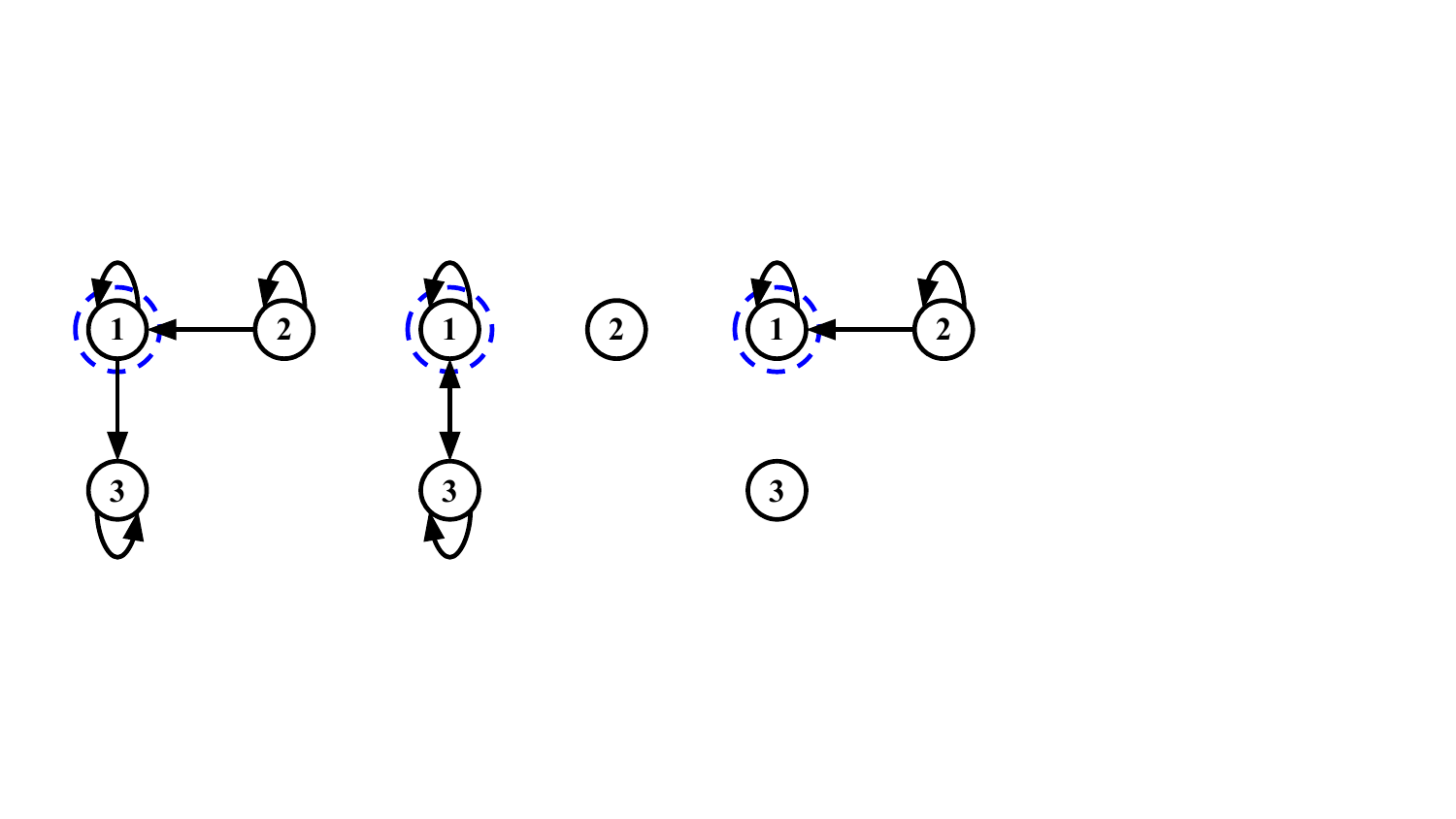}
            \caption{(Left) Original network. (Middle) The minimal-overlap network that generates $\epsilon$-similar measurements ($\epsilon \approx 0.92$). (Right) The minimal-overlap network that generates \textit{identical} measurements. Blue dashed circles indicate which nodes are measured.}\label{fig:similar_nets}
   \end{figure}

We seek an alternative network that generates $\epsilon$-close measurements. 
In this example, we first fix a feasible observability Gramian $\bar{W}_o$, which is produced by randomly generating a candidate network $A+\Delta$.
In our case, our chosen $\bar{W}_o$ satisfies $\sqrt{\lambda_{\max}(\bar{W}_o)} = 0.65$.
Then, applying Theorem \ref{thm:close_obsv} with $\|x_0\| = 1$, we obtain $\|e(t)\|_{\mathcal{L}_2} \leq 0.65\sqrt{2}\approx 0.92$.
Note that fixing $\bar{W}_o$ does not uniquely determine $\Delta$ (further discussion is provided in Section \ref{subsec:spec_gram}).
Then, we seek $\Delta$ such that the resulting perturbed network has minimal overlap with the network encoded in $A$
by solving
\begin{equation}\label{eq:min_similar_fixed_gram}
    \begin{aligned}
        \min_{\Delta} &\ \|\text{vec}( Z \odot (A+\Delta))\|_{1}\\
        \textrm{s.t.} &\ \eqref{eq:lyap}.
    \end{aligned}
\end{equation}
This problem is convex as $\bar{W}_o$ is fixed.
Additionally, any solution will generate $\epsilon$-close measurements (with $\epsilon 
\approx 0.92$) as guaranteed by the above analysis.
We solve \eqref{eq:min_similar_fixed_gram} exactly to arrive at the minimal-overlap network:
\begin{equation}\label{eq: example_most_diss}
    A + \Delta = \begin{bmatrix}
    -2 & 0 & 0.1 \\
    0 & 0 & 0 \\
    0.833 & 0 & -2
\end{bmatrix}.
\end{equation}
Note that since we did not explicitly enforce Assumption \ref{assump: hurwitz}, $A+\Delta$ has one zero eigenvalue and the Gramian may not be the unique solution to \eqref{eq:lyap}. However, we verified that this eigenvalue is unobservable (see Remark \ref{rem: unobserved unstable}), and that the Gramian of the observable part of \eqref{sys:aug} matched the fixed Gramian after a similarity transform.
Thus, Theorem \ref{thm:close_obsv} is applicable and our computed value of $\epsilon$ holds.
We now show that the resulting system indeed generates $\epsilon$-close measurements. 
In Fig.~\ref{fig:similar_obsv}, we show measurements  $y(t)$ and $\tilde{y}(t)$ for the original system and minimal-overlap system, respectively; here, we selected the initial condition so that $\| x_0\|_2 = 1$. We see that the trajectories remain close over the entire simulation; the error norm is $\| e(t)\|_{\mathcal{L}_2} \approx 0.036$, which is much less than the value of $\epsilon \approx 0.92$ predicted by Theorem \ref{thm:close_obsv}. In Fig.~\ref{fig:similar_nets}, we display the corresponding network structures. We see that the general intuition developed in Section \ref{sec:identical} is violated as node 2, despite influencing measured node 1, has all connections removed; this is compensated by node 3's influence on node 1. For comparison, we also include the minimal-overlap network that produces \textit{identical} measurements.
We see that allowing measurements to be similar instead of identical can result in significant structural variations.


\subsection{Sequential Convex Programming for Minimizing Edge Overlap}
We now generalize \eqref{eq:min_similar_fixed_gram} in order to jointly optimize over candidate perturbations $\Delta$ and Gramians $\bar{W}_o$. 
The following program computes the minimal-overlap network (analogous to \eqref{eq:min_l1}) that generates $\epsilon$-close measurements as the original:
\begin{equation}\label{eq:min_similar}
    \begin{aligned}
        \min_{\Delta, \bar{W}_o, P} &\ \|\text{vec}( Z \odot (A+\Delta))\|_{1}\\
        \textrm{s.t.} &\ \eqref{eq:lyap}, \quad
        \ \bar{W}_o \prec \frac{\epsilon^2}{2 \| x_0\|_2^2}I \\
        & (A+\Delta)^\top P + P (A+\Delta) \prec 0 , \quad P \succ 0 .
    \end{aligned}
\end{equation}

Solving \eqref{eq:min_similar} poses several challenges.
First, the constraint \eqref{eq:lyap} is bilinear (nonconvex) due to the product of variables $\Delta$ and $\bar{W}_o$. 
Second, certain choices of $\epsilon$ will lead to infeasibility since Theorem \ref{thm:close_obsv} is sufficient but not necessary, thus, the related eigenvalue constraint $\bar{W}_o \prec \frac{\epsilon^2}{2\| x_0\|^2_2}I$ can be overly restrictive.
As an example, setting $\epsilon = 0$ (i.e., requiring identical measurements) would require $\lambda_{\max}(\bar{W}_o) = 0$; this would preclude the solution $\Delta = 0$ (which trivially generates identical measurements) as it gives $\lambda_{\max}(\bar{W}_o) \neq 0$.
Lastly, the explicit stability constraint to align with Assumption \ref{assump: hurwitz}, i.e.,
\begin{equation}\label{eq: lyap stability}
    (A+\Delta)^\top P + P (A+\Delta) \prec 0 
\end{equation}
is also bilinear. 

To overcome these challenges, we make the following modifications to \eqref{eq:min_similar}.
We restrict ourselves to symmetric system matrices (i.e., undirected graphs) which makes the enforcement of stability equivalent to a convex conic constraint:
\begin{equation}\label{eq: stability}
    A+\Delta \prec 0. 
\end{equation}
This is a reasonable restriction as many of the connections in real-world brain networks (i.e., our motivating application) are reciprocal \cite{VANESSEN_2019}. 
To relax the restrictive eigenvalue constraint, we modify the objective:  
\begin{equation}\label{eq: cost SCP}
    f_{A}^{\zeta}(\Delta, t) = \zeta\|\text{vec}( Z \odot (A+\Delta))\|_{1} + t,
\end{equation}
and add new constraints
\begin{equation}\label{eq: relax_eig}
    \bar{W}_o \preceq tI , \quad t > 0 .
\end{equation}
Parameter $\zeta$ sets the balance between relaxing the hard eigenvalue constraint to ensure feasibility and finding a minimal-overlap network that generates sufficiently similar measurements. 
When we increase $\zeta$, we allow measurements to be less similar in order to find systems with more edges removed.

These modifications lead to the following program:
\begin{equation} \label{opt: still_bilinear}
    \begin{aligned}
        \min_{\Delta, \bar{W}_o, t} &\ f_A^\zeta(\Delta, t)\\
        \textrm{s.t.} &\ \eqref{eq:lyap}, \quad \eqref{eq: stability}, \quad
        \eqref{eq: relax_eig} .
    \end{aligned}
\end{equation}

\begin{remark}
    The technique discussed here is not limited to the objective \eqref{eq: cost SCP} used to determine the minimal-overlap network. This objective can be modified to enforce other desirable structural features. For instance, to generate sparse networks one could modify the cost to 
    \begin{equation}
        \| \text{\normalfont vec}(A + \Delta)\|_1 + t .
    \end{equation}
\end{remark}

The modified program \eqref{opt: still_bilinear} overcomes the infeasibility issue present in the original problem \eqref{eq:min_similar}, and restricts nonconvexity to a single bilinear constraint \eqref{eq:lyap}.
To solve it, we apply the sequential convex programming (SCP) technique described in \cite{FARDAD_2014, MAO_2016, REYNOLDS_2020}. 
In this approach, we locally linearize the bilinear constraint.
This allows us to approximate nonconvex program \eqref{opt: still_bilinear} with a convex program; we then solve this program, re-linearize around its solution, and repeat until termination conditions are met. 
We first describe the linearization process.
Partitioning the observability Gramian for the augmented system as
\begin{equation}
    \bar{W}_o = \begin{bmatrix}
        W_o & \bar{W}_{12}\\ \bar{W}_{12}^\top & \bar{W}_{22}
    \end{bmatrix},
\end{equation}
where $W_o$ is the observability Gramian for \eqref{sys:orig}, the constraint \eqref{eq:lyap} is equivalent to requiring 
\begin{subequations}
\begin{align}
        \bar{W}_{12}A + A^\top \bar{W}_{12} + \bar{W}_{12} \Delta  &= C^\top C , \label{eq: constraint_1}\\
    \bar{W}_{22}A + A^\top \bar{W}_{22} + \bar{W}_{22}\Delta + \Delta^\top \bar{W}_{22} &= -C^\top C. \label{eq: constraint_2}
\end{align}
\end{subequations}
To eliminate the bilinear matrix product terms, we linearize around the current best estimates $\hat{W}_{ij}$ and $\hat{\Delta}$ of $\bar{W}_{ij}$ and $\Delta$.
At initialization, these are set to be $\hat{W}_{12} = -{W}_o$, $\hat{W}_{22} = {W}_o$, and $\hat \Delta = 0$, which satisfy \eqref{eq:lyap}.
In subsequent iterations, these are obtained from the solution of the previous iteration's convex program.
The linearization of the matrix product is  
\begin{equation}\label{eq: lin_mat_prod}
    \bar{W}_{ij} \Delta \approx  - \hat{W}_{ij} \hat{\Delta} + \hat{W}_{ij} \Delta + \bar{W}_{ij} \hat{\Delta}.
\end{equation}
Substituting \eqref{eq: lin_mat_prod} into  \eqref{eq: constraint_1} and \eqref{eq: constraint_2} yields the following constraints:
\begin{subequations}
\begin{align}
\begin{split}
    &\bar{W}_{12}A + A^\top \bar{W}_{12} - \hat{W}_{12} \hat{\Delta} +\hat{W}_{12} \Delta +  \bar{W}_{12} \hat{\Delta} + S_1\\ &= C^\top C ,\label{eq: constraint_1_lin}
\end{split}
\\
\begin{split}
       & \bar{W}_{22}A + A^\top \bar{W}_{22} - \hat{W}_{22} \hat{\Delta}+ \hat{W}_{22} \Delta +  \bar{W}_{22} \hat{\Delta} -  \hat{\Delta}^\top \hat{W}_{22}+\\
       & \Delta^\top \hat{W}_{22}  +   \hat{\Delta}^\top \bar{W}_{22} + S_2 = -C^\top C \label{eq: constraint_2_lin}.
\end{split}
\end{align}
\end{subequations}

Here, we include slack variables $S_1$ and $S_2$ to overcome any artificial infeasibility induced by the linearization; they will be heavily penalized via an augmented cost in order to ensure that they are not used unnecessarily.
Slack variables (also termed \textit{virtual controls}) are commonly used in the SCP literature \cite{MAO_2016, REYNOLDS_2020}.

Linearization leads to the following convex subproblem, which is solved at each iteration of the SCP:
\begin{equation}\label{eq:convex_subprob}
    \begin{aligned}
        \underset{\substack{\Delta, \bar{W}_{12}, \bar{W}_{22},\\  t, S_1, S_2}}{\min} &\ f_{A}^{\zeta}(\Delta, t) + \lambda \big( \|S_1\|_F + \|S_2\|_F\big) \\
        \textrm{s.t.} &\ \eqref{eq: constraint_1_lin}, \quad \eqref{eq: constraint_2_lin},  \quad \eqref{eq: stability}, \quad
         \eqref{eq: relax_eig}, \\
        &\| \bar{W}_{12} - \hat{W}_{12}\|_F \leq \gamma, \quad  \| \bar{W}_{22} - \hat{W}_{22}\|_F \leq \gamma, \\
        &\| \Delta - \hat{\Delta}\|_F \leq \gamma.
    \end{aligned}
\end{equation}

Here, $\gamma$ represents a trust-region radius, and $\lambda$ represents a penalty parameter, which is set to a large value to ensure the slack variables remain small. 
At each iteration, $\gamma$ is updated to ensure that the linearized subproblem \eqref{eq:convex_subprob} is a reasonable local representation of \eqref{opt: still_bilinear}. 
Specifically, as in \cite{MAO_2016, REYNOLDS_2020}, we define bilinear constraint residuals 
\begin{equation}
\begin{aligned}
    r_{12}^J(\bar{W}_{12}, \Delta ) &= \|\bar{W}_{12}A + A^\top \bar{W}_{12} + \bar{W}_{12} \Delta  - C^\top C \|_F, \\
    r_{22}^J(\bar{W}_{22}, \Delta ) &= \| \bar{W}_{22}(A+\Delta) + (A+\Delta)^\top \bar{W}_{22}  +C^\top C \|_F
\end{aligned}
\end{equation}
and linearized constraint residuals
\begin{equation}
\begin{aligned}
    r_{12}^L(\bar{W}_{12}, \Delta, \hat{W}_{12}, \hat{\Delta} ) &= \|\bar{W}_{12}A + A^\top \bar{W}_{12} - \hat{W}_{12} \hat{\Delta}\\ &\quad + \hat{W}_{12} \Delta + \bar{W}_{12} \hat{\Delta} - C^\top C  \|_F, \\
    r_{22}^L(\bar{W}_{22}, \Delta, \hat{W}_{22}, \hat{\Delta} ) &= \| \bar{W}_{22}A + A^\top \bar{W}_{22} - \hat{W}_{22} \hat{\Delta}\\ & \quad+ \hat{W}_{22} \Delta  + \bar{W}_{22} \hat{\Delta} -  \hat{\Delta}^\top \hat{W}_{22}\\ &\quad+ \Delta^\top \hat{W}_{22}  +  \hat{\Delta}^\top \bar{W}_{22}  +C^\top C \|_F
\end{aligned}
\end{equation}
and the corresponding augmented costs
\begin{equation}\label{eq: scp costs}
    \begin{aligned}
         J &=  f_{A}^{\zeta}(\Delta, t) +  \lambda \big(  r_{12}^J(\bar{W}_{12}, \Delta ) +   r_{22}^J(\bar{W}_{22}, \Delta )
   \big), \\
   L &= f_{A}^{\zeta}(\Delta, t) + \lambda \big( r_{12}^L(\bar{W}_{12}, \Delta, \hat{W}_{12}, \hat{\Delta} ) \\ &+ r_{22}^L(\bar{W}_{22}, \Delta, \hat{W}_{22}, \hat{\Delta} )
   \big).
    \end{aligned}
\end{equation}
From these costs, we compute the relative error quantity 
\begin{equation}
    \rho  = \frac{J - L}{L}
\end{equation}
and shrink or expand the trust region (i.e., adjust $\gamma$) based on its magnitude.
To prevent the algorithm from stalling due to an overly conservative (small) trust region, we restrict $\gamma$ to be no smaller than some predefined parameter $\gamma_{\textrm{min}}$.
The magnitude of $\rho$ also encodes information about how similar the change in the nonconvex cost is to that of the linearized subproblem cost (see \cite[Fig. 2]{REYNOLDS_2020}); if it is too large, we reject the current candidate (i.e., solution to the current subproblem) altogether.

To assess convergence, we compute 
\begin{equation}\label{eq: hat_J}
    \hat{J} =   f_{A}^{\zeta}(\hat{\Delta}, t) +  \lambda \big(  r_{12}^J(\hat{W}_{12}, \hat{\Delta} ) +   r_{22}^J(\hat{W}_{22}, \hat{\Delta} )
   \big)
\end{equation}
and
\begin{equation}
    \hat{J} - L. 
\end{equation}
Iterations terminate when this difference falls below a predetermined threshold $\epsilon_{\textrm{tol}}$ \cite{REYNOLDS_2020, MAO_2016} or when the number of iterations $k$ reaches some predetermined maximum $k_{\textrm{max}}$.
The overall approach is summarized in  Algorithm \ref{alg: SCP}, which uses trust region update rules described in \cite{REYNOLDS_2020}. 
Trust region updates require parameters $ \rho_0 < \rho_1 < \rho_2$ which partition the interval $(0,1)$ and $\alpha, \beta$ which scale the trust region depending on where $\rho$ falls within this interval.
Example parameter choices can be found in Section \ref{sec:simulations}. 

This algorithm solves a relaxed version \eqref{opt: still_bilinear} of the original minimal-overlap problem \eqref{eq:min_similar}. Due to nonconvexity, it is not guaranteed to compute an optimal solution to \eqref{opt: still_bilinear}.
However, as we will see in simulations, the algorithm computes a valid alternative network which generates similar measurements and has substantially different structure.

\begin{algorithm}
\caption{Minimal-Overlap Network with Similar Measurements}
    \begin{algorithmic}[1]\label{alg: SCP}
        \REQUIRE $A, C, W_o$ \\
        $\zeta, \lambda, \gamma_{\textrm{init}}, \gamma_{\textrm{min}}, k_{\textrm{max}}, \epsilon_{\textrm{tol}} > 0$ \\       
        $\rho_0, \rho_1, \rho_2 \in (0 ,1)$ , $\alpha, \beta> 1 $ 
        \ENSURE $\Delta,\bar{W}_{12}, \bar{W}_{22}, t$ \\
        \STATE $k \gets 0$, $\gamma \gets \gamma_{\textrm{init}}$
        \STATE $\hat{\Delta} \gets 0$, $\hat{W}_{12} \gets -{W}_o$, $\hat{W}_{22} \gets {W}_o$
        \WHILE{$k < k_{\textrm{max}} \textbf{ and } \hat{J} - L > \epsilon_{\textrm{tol}} $ }
           \STATE solve \eqref{eq:convex_subprob} to obtain $\Delta, \bar{W}_{12}, \bar{W}_{22}$, $t$
           \STATE compute \eqref{eq: scp costs} to obtain $J, L$
           \STATE compute \eqref{eq: hat_J} to obtain $\hat{J}$
           \STATE $\rho \gets \frac{J-L}{L}$
           \IF{$\rho < \rho_0$}
                \STATE $\gamma \gets \max(\beta \gamma, \gamma_{\textrm{min}})$
                \STATE $\hat{W}_{12} \gets \bar{W}_{12}, \quad \hat{W}_{22} \gets \bar{W}_{22}, \quad \hat{\Delta} \gets \Delta$ 
           \ELSIF{$\rho < \rho_1$}
                \STATE $\hat{W}_{12} \gets \bar{W}_{12}, \quad \hat{W}_{22} \gets \bar{W}_{22}, \quad \hat{\Delta} \gets \Delta$ 
           \ELSIF{$\rho < \rho_2$}
                \STATE $\gamma \gets \gamma/\alpha$
                \STATE $\hat{W}_{12} \gets \bar{W}_{12}, \quad \hat{W}_{22} \gets \bar{W}_{22}, \quad \hat{\Delta} \gets \Delta$ 
           \ELSE
                \STATE $\gamma \gets \gamma/\alpha$
           \ENDIF
           \STATE $k \gets k + 1$
        \ENDWHILE
    \end{algorithmic}
\end{algorithm}

 

\subsection{Spectral Trends of the Lyapunov Equation}\label{subsec:spec_gram}
Recall that for a given feasible Gramian $\bar{W}_o$, multiple perturbations $\Delta$ are possible which correspond to multiple augmented state matrices $\bar{A}$. 
We now analyze the Lyapunov equation \eqref{eq:lyap} to better understand this relationship.

Since $\bar{W}_o$ is a real symmetric matrix, we can diagonalize it using an orthonormal matrix $V$, where $\bar{W}_o = VDV^\top$ and $D$ is a diagonal matrix containing eigenvalues of $\bar{W}_o$.
We partition $V$ as $V = \begin{bmatrix}
    V_o & V_{\bar{o}}
\end{bmatrix}$, where $l := \text{dim}(\mathcal{N}(\bar{W}_o))$, $V_o \in \mathbb{R}^{2n \times (2n-l)}$, and $V_{\bar{o}} \in \mathbb{R}^{2n \times l}$.
The columns of $V_o$ and $V_{\bar{o}}$ form a basis for the observable and the unobservable subspace of $\bar\Sigma$, respectively. 
Correspondingly, $D$ is partitioned as $D = \text{blkdiag}(\Lambda, 0)$ where $\Lambda \in \mathbb{R}^{(2n-l) \times (2n-l)}$ is full rank. 
Then, we can rewrite \eqref{eq:lyap} as 
\begin{equation}\label{eq:lyap_diagonalized}
    VDV^\top\bar{A} + \bar{A}^\top VDV^\top= - \bar{C}^\top \bar{C}.
\end{equation}
Pre- and post-multiplying \eqref{eq:lyap} by $V^\top$ and $V$ to obtain
\begin{equation}\label{eq:expansion}
    DV^\top\bar{A}V + V^\top\bar{A}^\top VD= - (\bar{C}V)^\top (\bar{C}V).
\end{equation}
where \begin{equation}\label{eq: obsv_decomp}
    V^\top\bar{A} V = \begin{bmatrix}
        \check{A}_o & 0 \\ \check{A}_{21} & \check{A}_{\bar{o}} 
    \end{bmatrix},~~  \bar{C}V = \begin{bmatrix}
        \check{C}_o & 0
    \end{bmatrix}
\end{equation} 
correspond to an observability decomposition of $\bar{\Sigma}$. 
Here, matrices $V_o, V_{\bar{o}}, \check{C}_o, \Lambda$ are fixed while matrices $\check{A}_o, \check{A}_{21}$ and $\check{A}_{\bar{o}}$ are variable.
These variables parameterize $\Delta$ and therefore $\bar{A}$.
The decomposition allows us to reduce \eqref{eq:expansion} to


\begin{equation}\label{eq: lyap_simplified}
    \Lambda\check{A}_o + \check{A}_o^\top \Lambda= -\check{C}_o^\top \check{C}_o.
\end{equation}
With this simplified form of \eqref{eq:lyap} we can establish the following theorem.
\begin{theorem}
    Let matrices $V_o, V_{\bar{o}}, \check{C}_o, \Lambda$ correspond to some feasible augmented observability Gramian $\bar{W}_o$. Then, for all perturbations $\Delta$ satisfying Assumption \ref{assump: hurwitz} and \eqref{eq:lyap}, there exist matrices $\check{A}_{21}$ and $\check{A}_{\bar{o}}$ and skew-symmetric matrix $S$ such that the following equation is satisfied:    
    \begin{multline}\label{eq:set_similar}
     \begin{bmatrix}
            A & 0 \\
            0 & A+ \Delta 
        \end{bmatrix} = 
       -\frac{1}{2}V_{o}\Lambda^{-1}\check{C}_o^\top \check{C}_oV_{o}^\top + \\V_{o} \Lambda^{-1/2}S\Lambda^{1/2}V_o^\top + V_{\bar{o}} \check{A}_{21}V_{o}^\top + V_{\bar{o}}\check{A}_{\bar{o}}V_{\bar{o}}^\top
    \end{multline}
\end{theorem}

\begin{proof}  
Since \eqref{eq:lyap} holds, its simplified form \eqref{eq: lyap_simplified} must also hold by previous analysis. 
We will show that manipulating this simplified form leads to \eqref{eq:set_similar}.

Following \cite{FERNANDO_1981}, we pre- and post-multiply \eqref{eq: lyap_simplified} by $\Lambda^{-1/2}$:
\begin{equation}
    \Lambda^{1/2}\check{A}_o\Lambda^{-1/2} + \Lambda^{-1/2}\check{A}_o^\top \Lambda^{1/2}= -\Lambda^{-1/2}\check{C}_o^\top \check{C}_o\Lambda^{-1/2}.
\end{equation}
Notice that on the left hand side of the equation we have an expression for twice the symmetric part of the matrix $\Lambda^{1/2}\check{A}_o\Lambda^{-1/2}$. 
Thus we may conclude that the symmetric part of $\Lambda^{1/2}\check{A}_o\Lambda^{-1/2}$ is 
$-\frac{1}{2}\Lambda^{-1/2}\check{C}_o^\top \check{C}_o\Lambda^{-1/2}$. 
In general, any matrix can be expressed a sum of its symmetric and skew-symmetric parts; applying this to $\Lambda^{1/2}\check{A}_o\Lambda^{-1/2}$ yields
\begin{equation}
    \Lambda^{1/2}\check{A}_o\Lambda^{-1/2} = -\frac{1}{2}\Lambda^{-1/2}\check{C}_o^\top \check{C}_o\Lambda^{-1/2} + S,
\end{equation}
where $S$ is an arbitrary skew-symmetric matrix.
Pre- and post-multiply by $\Lambda^{-1/2}$ and $\Lambda^{1/2}$: 
\begin{equation}
    \check{A}_o = -\frac{1}{2}\Lambda^{-1}\check{C}_o^\top \check{C}_o + \Lambda^{-1/2}S\Lambda^{1/2}.
\end{equation}
Applying \eqref{eq: obsv_decomp} to find the augmented state matrix
\begin{equation}
\bar{A} = 
    V \left(
  \begin{bmatrix} -\frac{1}{2}\Lambda^{-1}\check{C}_o^\top \check{C}_o+ 
    \Lambda^{-1/2}S\Lambda^{1/2} & 0 \\
        \check{A}_{21} &  \check{A}_{\bar{o}} 
    \end{bmatrix} \right)V^\top.
\end{equation}
This can be further simplified by performing the block matrix multiplication to yield \eqref{eq:set_similar}; since the equation holds, $\check{A}_{21}, \check{A}_{\bar{o}}$, and skew-symmetric $S$ exist as required, and can be constructed using the above manipulations.

\end{proof}

We see from \eqref{eq:set_similar} that for a given feasible $\bar{W}_o$, all systems producing similar measurements share a component
\begin{equation}
    -\frac{1}{2}V_{o}\Lambda^{-1}\check{C}_o^\top \check{C}_oV_{o}^\top,
\end{equation}
which is related to the observable subsystem of $\bar\Sigma$ given in \eqref{sys:aug}.
Conversely, all systems differ by the skew-symmetric matrix $S$ and the two free matrices $\check{A}_{21}$ and $\check{A}_{\bar o}$.

To gain some intuition, let us consider the case where the Gramian $\bar{W}_o$ has small eigenvalues, i.e., $\Lambda_{ii} \ll 1$.
In this case, by Theorem \eqref{thm:close_obsv}, the measurements are very similar and the error $e(t)$ is small (i.e., $\epsilon$ is small).
Then, the fixed term dominates the right hand side of \eqref{eq:set_similar}:
\begin{equation}
    \bar{A} \approx -\frac{1}{2}V_{o}\Lambda^{-1}\check{C}_o^\top \check{C}_oV_{o}^\top.
\end{equation}
This implies that only the observable term will contribute to the set of possible perturbed systems, which is consistent with our previous intuition from Section \ref{sec:identical} that the observable portions of the systems must be consistent.

On the other hand, consider the case where Gramian $\bar{W}_o$ has large eigenvalues, i.e., $\Lambda_{ii} \gg 1$.
This implies that we tolerate deviations in measurements, i.e., $\epsilon$ is large.
Then, the non-fixed terms dominate the right hand side of \eqref{eq:set_similar}:
\begin{equation}
    \bar{A}\approx
    V_{o} \Lambda^{-1/2}S\Lambda^{1/2}V_o^\top + V_{\bar{o}} \check{A}_{21}V_{o}^\top + V_{\bar{o}}\check{A}_{\bar{o}}V_{\bar{o}}^\top,
\end{equation}
which implies that the system can be significantly perturbed (i.e., with large $\Delta$) due to the free variables' influence.

\section{Simulations}\label{sec:simulations}

\subsection{Identical Measurements in Random Networks}

We apply results from Sections \ref{sec:identical} and \ref{sec:min_similar} to study random networks.
Two common random network models are considered: Erd\H{o}s-R\'{e}nyi and Watts-Strogatz networks.
The latter exhibit properties similar to brain networks \cite{BASSETT_2017}. 
We consider networks with $n=100$ nodes with edge presence probability $p = 1/6$ and edge flip probability (for Watts-Strogatz) $\beta = 1/30$. For the Watts-Strogatz networks, we connect each node to $K=3$ of its neighbors. 
For the Erd\H{o}s-R\'{e}nyi networks we also sample self-loops with the same edge presence probability $p$. 
Edge weights are sampled from a uniform distribution over the interval $[0,1]$.\footnote{In the conference version \cite{GILL_2026_ConfVers}, we erroneously stated edge weights are sampled from a standard normal distribution, we correct this remark here.}
We vary the number of measured nodes and, for each number, randomly select which nodes are measured.

\begin{figure}[thpb]
      \centering
      \includegraphics{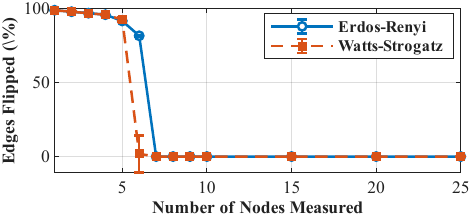}
      \caption{Percentage of edges flipped (i.e., removed/added) after finding the minimal-overlap network as more nodes are measured for Erd\H os-R\' enyi and Watts-Strogatz random networks. We deemed an edge present if the weight was greater $10^{-5}$. Results were averaged over $100$ trials with different random seeds.}
      \label{fig:random_networks}
   \end{figure}

Then, for each network and measurement scheme, we compute the minimal-overlap networks (which generate identical measurements) by solving \eqref{eq:LP} to obtain $A + \Delta$. 
We then compute the percentage of edges that have been flipped relative to the original network; this includes edges present in $A$ but not in $A+\Delta$, as well as edges present present in $A+\Delta$ but not in $A$.
Results are shown in Fig.~\ref{fig:random_networks}.
When measuring less than $5-6$ nodes, nearly all edges are flipped; the minimal-overlap network looks nothing like the original. 
However, as the number of measured nodes increases, there is a sharp decline in the percentage of edges flipped; when measuring $6$ or more nodes, nearly no edges are flipped.
This indicates a phase transition from completely unobservable to observable.
The same phase transition behavior was not observed in the similar-measurement case where even when the network is observable, many edges can still be flipped (see Section \ref{subsec: scp_exp}).

\subsection{Nonconvex Optimization of Random Networks}\label{subsec: scp_exp}

\begin{figure}
    \centering
    \includegraphics{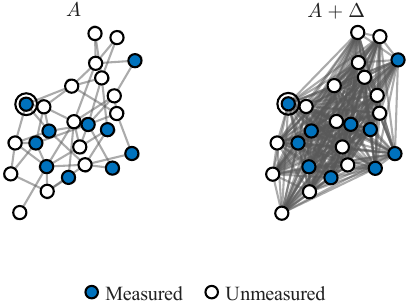}
    \caption{ Result of the sequential convex programming algorithm to solve \eqref{eq:min_similar}. (Left) Original network. (Right) Minimal-Overlap Network. Measured nodes are indicated in blue with the circled node indicating the measurement ($y_1$) plotted in Fig.~\ref{fig:compare_trajectories_erdos_similar}. We ran Algorithm \ref{alg: SCP} for 50 iterations with $\zeta = 10$, $(\rho_0, \rho_1, \rho_2) = (0.01, 0.2, 0.8)$, $\alpha = 4$, and $\beta = 2$. We set $\gamma_{\textrm{init}} = 0.05$ and $\gamma_{\textrm{min}} = 0.001$.}
    \label{fig:erdos_similar}
\end{figure}

We apply the SCP method from Section \ref{sec:close_obs} to compute a minimal-overlap network (which generates similar measurements) for an Erd\H{o}s-R\'{e}nyi
random network. 
The original network with 25 nodes is shown in Fig.~\ref{fig:erdos_similar} (Left).
Edge weights are sampled from a uniform distribution over $[0,1]$. We then subtract a scaled identity matrix to ensure the network is Hurwitz, and hence satisfies Assumption \ref{assump: hurwitz}.
We randomly selected 10 nodes to be measured, which are indicated in blue. 
In this particular case the pair $(A, C)$ was observable, implying, by Theorem \ref{thm:identical},  that no other system leads to identical measurements.
However, we are interested in the similar-measurement case which is less restrictive.
We ran Algorithm \ref{alg: SCP} for 50 iterations to generate a minimal-overlap network $A+\Delta$, this network is displayed in Fig.~\ref{fig:erdos_similar} (Right). 
Perturbation matrix $\Delta$ has total magnitude of $\| \Delta \|_F \approx 0.98$, indicating significant change to the edge weights. 
All edges present in $A$ are also present in $A+\Delta$. However, the weights of these edges changed; for $A$, we have $\| \text{vec}(Z \odot A )\|_1 \approx 2.98$, while for $A+\Delta$, we have $\|\text{vec}( Z \odot (A+ \Delta) )\|_1 \approx 2.35$.
In other words, the importance of existing edges were reduced.
The new network $A+\Delta$, which has 625 edges (including self-loops), is substantially denser than $A$, which has only 125 edges; in fact $A+\Delta$ is fully-connected.
We also note that $\|\Ob \Delta\|_F$ was on the order of $10^6$ which implies that changes to the edge weights violate Theorem \ref{thm:identical} which is expected since the pair $(A, C)$ is observable. This further emphasizes the differences between the identical-measurement and similar-measurement cases.
Overall, this example shows that even when the network is observable, allowing for small differences between observations can result in large differences in network structure.

\begin{figure}
    \centering
    \includegraphics{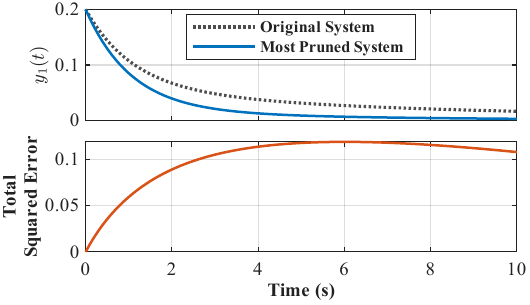}
    \caption{Measurements from the first measured node (indicated with a circle) in the networks displayed in Fig.~\ref{fig:erdos_similar} (Top) and the total squared error between all five measurements (Bottom). Original System corresponds to the evolution under $A$ and the Minimal-Overlap System corresponds to the evolution under $A+\Delta$.}
    \label{fig:compare_trajectories_erdos_similar}
\end{figure}

In Fig.~\ref{fig:compare_trajectories_erdos_similar}, we display the output from one of the measured nodes (indicated with a circle in Fig.~\ref{fig:erdos_similar}) for both the original system evolving under $A$ and the minimal-overlap system evolving under $A+\Delta$.
In the same figure, we also show the total squared error between the measurements of both systems at each moment in time, which is is relatively small over the entire trajectory.
At termination, Algorithm \ref{alg: SCP} outputs $t \approx 3.92$, which corresponds to a total cumulative error upper bound of $2.80$ as we used $\|x_0\| = 1$ for the simulation.

\begin{figure}
    \centering
    \includegraphics{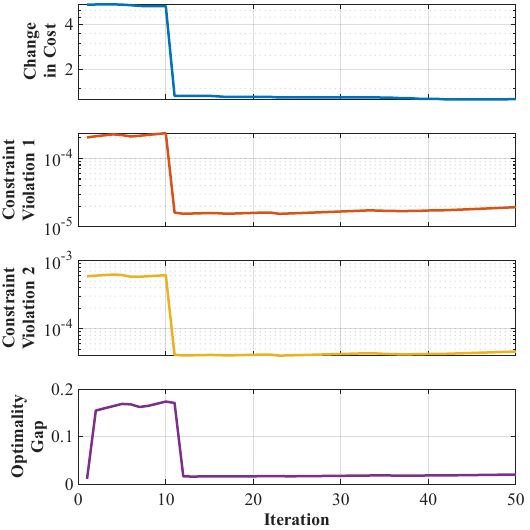}
    \caption{ We display a series of optimization metrics for the 50-iterate SCP that produced the minimal-overlap network. given in Fig.~\ref{fig:erdos_similar} (Left). We display the difference in the cost from successive iterates, constraint violation residuals $r_{12}^J(\bar{W}_{12}, \Delta )$ and $r_{22}^J(\bar{W}_{22}, \Delta )$, and the normalized optimality gap $\frac{\hat{J} - L}{\hat{J}}$.}
    \label{fig:opt_metrics}
\end{figure}

Finally, in Fig.~\ref{fig:opt_metrics}, we display a few optimization metrics in order to confirm both constraint satisfaction and local convergence of the algorithm.
First, we plot the change in the cost between two successive iterations ($k$) of the algorithm, i.e., 
\begin{equation}
    |f_A^{\zeta}(\Delta^k, t^k) - f_A^{\zeta}(\Delta^{k-1}, t^{k-1}) |.
\end{equation}
Then, we plot constraint violation residuals $r_{12}^J(\bar{W}_{12}, \Delta )$ (constraint violation 1) and $r_{22}^J(\bar{W}_{22}, \Delta )$ (constraint violation 2).
Lastly, we plot normalized optimality gap $
\frac{\hat{J} - L }{\hat{J}}$.
Over the course of optimization, the change in the cost decreases then plateaus.
Constraint violations are generally small.
Additionally, the optimality gap decreases, indicating that solution is tending to a locally optimal point \cite{MAO_2016}.
We remark that after the first iteration the perturbation $\Delta$ is very small and hence the optimality gap increases from the first to second iteration as the algorithm then moves out of the region near initialization which by definition has the value $\hat{J} - L = 0$. 
Together, these metrics allows us to conclude that Fig.~\ref{fig:erdos_similar} (Right) is a reasonable local solution to the minimal-overlap network optimization program \eqref{eq:min_similar}.

\section{Conclusions}\label{sec:conclusion}

In this work, we provided tools to understand the structural discrepancies that may arise during network inference from partial measurements.
These results provide a direct link between the set of networks that generate identical or similar measurements and observability properties.
Future work will utilize the presented results to design new inference algorithms that produce the set of all possible data-consistent networks as opposed to a single possible network.



\bibliographystyle{IEEEtran}

\bibliography{IEEEabrv,IEEEexample}

\begin{IEEEbiography}[{\includegraphics[width=1in,height=1.25in,clip,keepaspectratio]{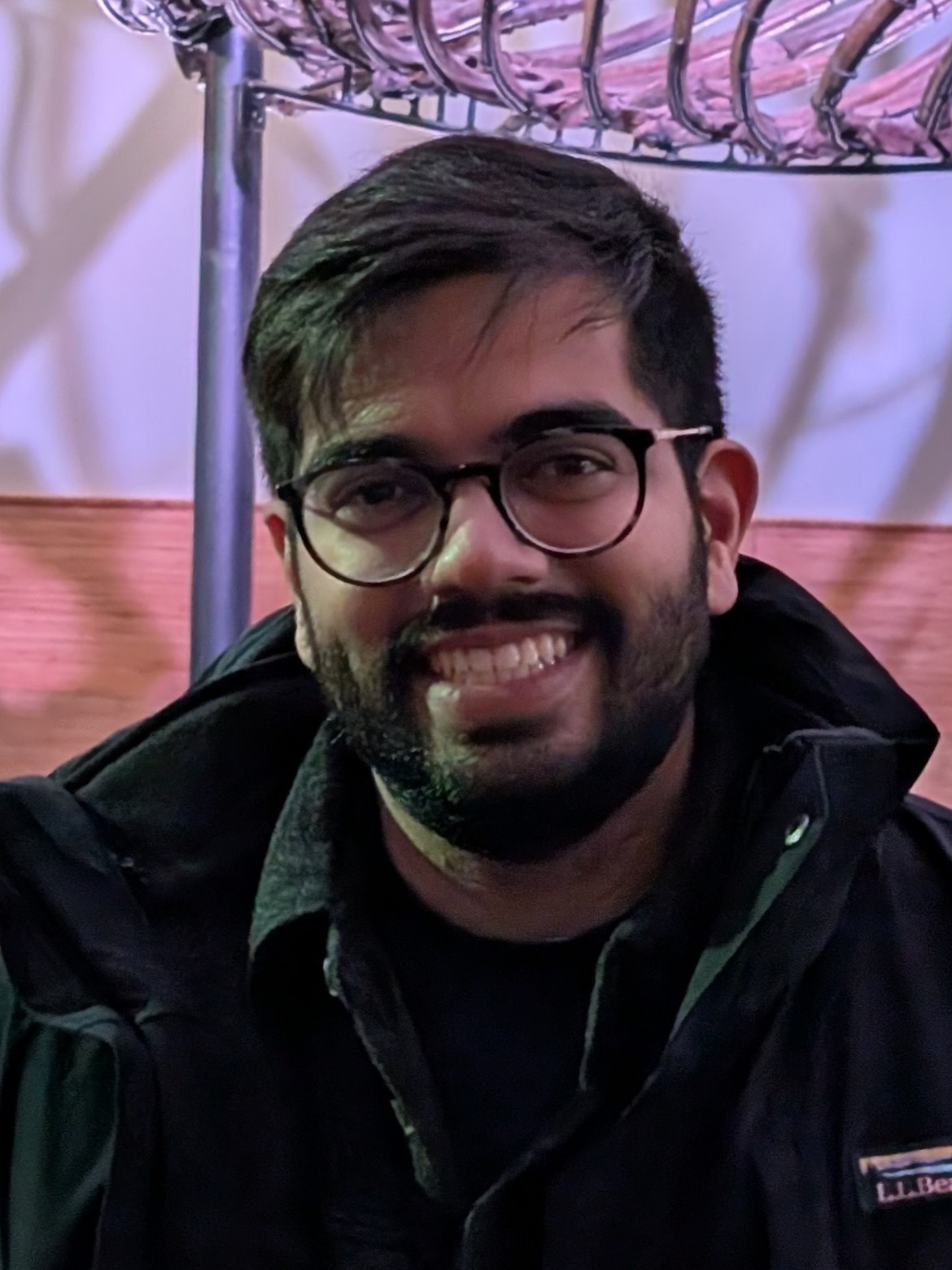}}]{Jaidev Gill} received the B.A.Sc. degree (with distinction) in engineering physics from the University of British Columbia, Vancouver, BC, Canada, in 2024 and the M.S. degree in electrical and computer engineering from the University of Michigan, Ann Arbor, MI, USA, in 2025 where he is currently a candidate for the Ph.D degree in the same field. 

His Ph.D. research is partially supported by the Natural Sciences and Engineering Research Council of Canada via a Canada Graduate Research Scholarship-Doctoral (CGRS D). His research interests include complex networks, nonlinear systems, and optimal control.  
\end{IEEEbiography}

\begin{IEEEbiography}[{\includegraphics[width=1in,height=1.25in,clip,keepaspectratio]{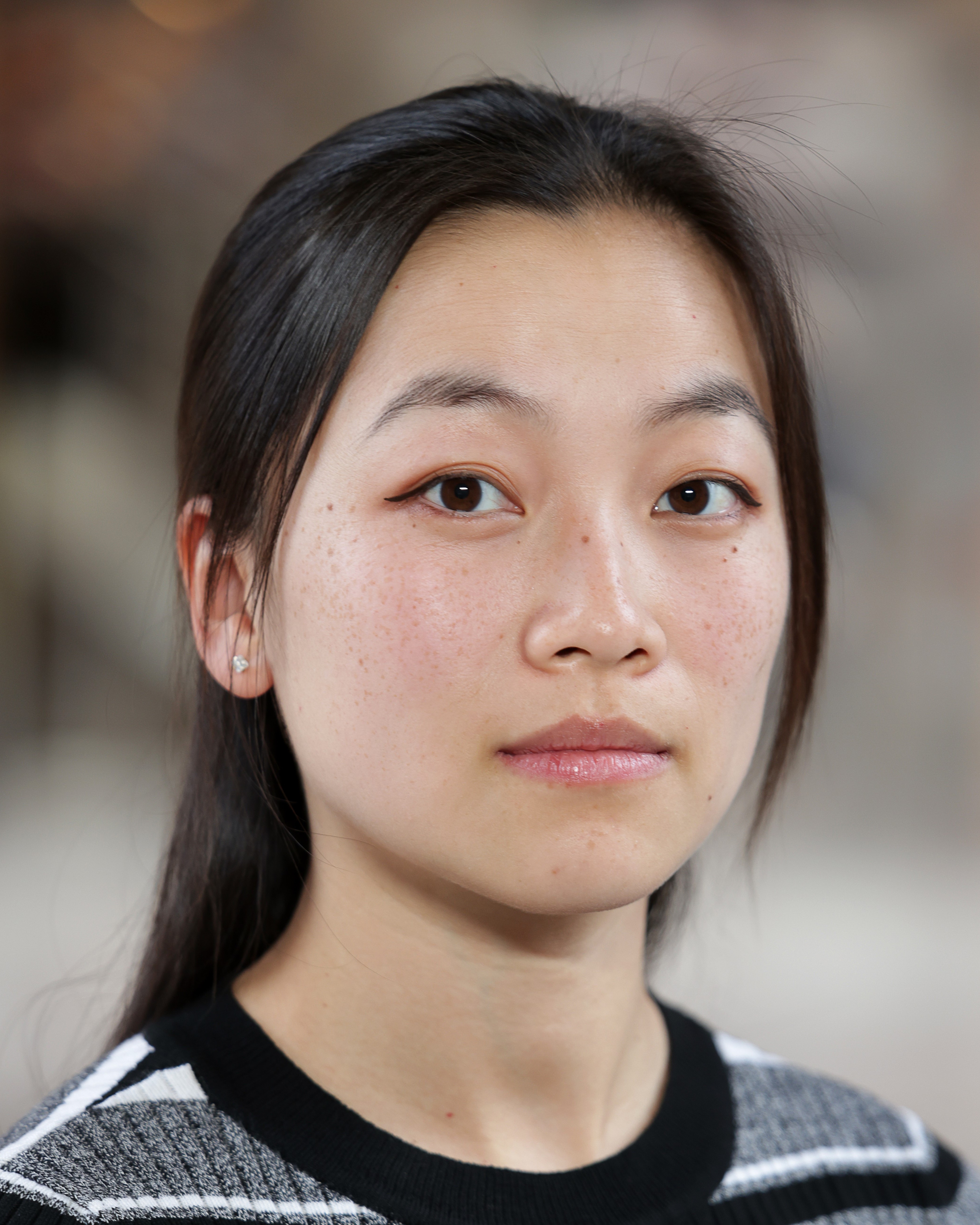}}]{Jing Shuang (Lisa) Li} received the B.A.Sc. degree in engineering science from the University of Toronto, Toronto, Canada in 2018; she received the Ph.D. in Control and Dynamical Systems from the California Institute of Technology, Pasadena, USA, in 2023; she is currently an Assistant Professor at the University of Michigan, Ann Arbor, USA. Her research interests include distributed control, resource-constrained control, computation via dynamics, and large-scale systems, with applications in both engineering and neuroscience.
\end{IEEEbiography}

\end{document}